\documentclass[a4paper,11pt]{article}
\usepackage{pos}

\usepackage[symbol]{footmisc}
\usepackage[english]{babel}
\usepackage{graphicx}
\usepackage{graphics}
\usepackage{braket}
\usepackage{bbold}
\usepackage{amsmath}
\usepackage{nicefrac}
\usepackage{dcolumn}
\usepackage{bm}
\usepackage{slashed}
\usepackage{datetime}
\usepackage{mciteplus}
\usepackage{multirow}
\usepackage{siunitx}
\usepackage{booktabs}
\usepackage{color, soul}
\usepackage[usenames,dvipsnames]{xcolor}
\usepackage{float}
\usepackage[utf8]{inputenc}
\usepackage[normalem]{ulem}
\usepackage{mathtools}
\usepackage{setspace}
\usepackage{comment}
\renewcommand{\thefootnote}{\fnsymbol{footnote}}

\newcommand{\LL}{{\rm LL/LO}}

\newcommand{\NLLp}{{\rm NLL/NLO^+}}

\newcommand{\HENLOp}{{\rm HE}\mbox{-}{\rm NLO^+}}

\newcommand{\DY}{\Delta Y}

\newcommand{\PQc}{P_{5c}}

\newcommand{{\HFNRevo}}{\tt HF-NRevo}

\title{Pentaquarks from Multimodal Fragmentation \\ at NLL/NLO$^+$}
\ShortTitle{Pentaquarks from Multimodal Fragmentation at NLL/NLO$^+$}

\author*[a]{Francesco Giovanni Celiberto}

\affiliation[a]{Departamento de Física y Matemáticas, Universidad de Alcalá (UAH), Campus Universitario, \\ Alcalá de Henares, E-28805, Madrid, Spain}

\emailAdd{francesco.celiberto@uah.es}

\abstract{We investigate the production of all-heavy pentaquark states in the high-energy limit of QCD, with phenomenological emphasis on all-charm configurations. 
We introduce {\tt PQ5Q1.1}, an updated set of multimodal collinear fragmentation functions (FFs) that extends our previous release by incorporating a systematic assessment of perturbative missing higher-order uncertainties and nonperturbative effects associated with the transverse-momentum structure of the heavy-quark bound-state wave function. 
The multimodal construction accounts for two structurally distinct fragmentation mechanisms, corresponding to compact multiquark and scalar-diquark configurations. 
We then employ the \textsc{(sym)Jethad} interface to study semi-inclusive pentaquark-plus-jet production at NLL/NLO$^+$ accuracy, focusing on rapidity-differential rates at the HL-LHC and at a future 100~TeV FCC. 
Our results provide an uncertainty-aware connection between heavy-flavor fragmentation, exotic-hadron structure, and high-energy QCD phenomenology.}

\FullConference{The 33rd International Workshop on Deep Inelastic Scattering and Related Subjects (DIS2026)\\
4-8 May 2026\\
Bologna, Italy\\}

\begin{document}
\maketitle

\section{Introductory remarks}
\label{sec:introduction}
Heavy-flavor production provides a particularly effective testing ground for the interplay between perturbative QCD and hadron formation.
The heavy-quark mass introduces a hard reference scale, while the transition from partonic degrees of freedom to physical hadrons remains sensitive to long-distance dynamics.
This makes heavy-flavored final states natural probes of both precision QCD and hadron structure.
The same logic can be extended beyond conventional mesons and baryons.
The increasing experimental evidence for exotic candidates has established multiquark spectroscopy as an active frontier of strong-interaction physics.
In particular, all-heavy systems are theoretically appealing because the absence of light valence constituents reduces the number of genuinely soft scales and enhances the role of heavy-quark dynamics.
The observation of fully charmed structures in double-$J/\psi$ final states~\cite{LHCb:2020bwg,ATLAS:2023bft,CMS:2023owd}, together with the discovery of hidden-charm pentaquark candidates at LHCb~\cite{Aaij:2015tga,Aaij:2019vzc,LHCb:2020jpq,LHCb:2022ogu}, has therefore provided strong motivation for developing quantitative descriptions of exotic-hadron production.
At sufficiently large transverse momentum, single-parton fragmentation offers a natural leading-power description of heavy-hadron formation.
This approach has long been used for quarkonia, starting from perturbative calculations of gluon- and heavy-quark-initiated fragmentation~\cite{Braaten:1993rw,Braaten:1993mp} and later including higher-order corrections~\cite{Zheng:2019gnb,Zheng:2021sdo}.
The combination of such initial-scale inputs with DGLAP evolution eventually led to variable-flavor-number-scheme (VFNS) fragmentation frameworks for quarkonia and other heavy systems~\cite{Celiberto:2022dyf_short,Celiberto:2023fzz,Celiberto:2022keu,Celiberto:2024omj}.
More recently, this strategy has been generalized to exotic configurations through dedicated FF families for heavy-light and all-heavy tetraquarks~\cite{Celiberto:2023rzw,Celiberto:2024mrq,Celiberto:2024mab,Celiberto:2025dfe,Celiberto:2025ziy,Celiberto:2026kks,Celiberto:2024beg}, as well as to pentaquarks and triply heavy baryons~\cite{Celiberto:2025ipt,Celiberto:2026ooh,Celiberto:2025ogy,Celiberto:2026qiz}.
These developments are naturally complemented by the heavy-flavor nonrelativistic evolution (HF-NRevo) scheme~\cite{Celiberto:2025euy,Celiberto:2024mex_article,Celiberto:2024bxu,Celiberto:2024rxa,Celiberto:2025xvy,Celiberto:2026rzi,Celiberto:2026zss}, which provides a common environment for evolving heavy-hadron fragmentation inputs and propagating their theoretical uncertainties.
Within this program, recent releases such as {\tt NRFF1.0} for pseudoscalar quarkonia and {\tt TQ4Q1.1}/{\tt TQ4Q2.0} for all-heavy tetraquarks have progressively moved heavy-hadron fragmentation toward an uncertainty-aware description~\cite{Celiberto:2025euy,Celiberto:2025ziy,Celiberto:2026kks}.
Here we extend this strategy to all-heavy pentaquarks through the {\tt PQ5Q1.1} FF set~\cite{Celiberto:2026rdk}.
The new determination supersedes the previous {\tt PQ5Q1.0} release~\cite{Celiberto:2025ipt} and introduces two structurally distinct fragmentation modes.
One describes a compact multiquark configuration, whereas the second is based on a scalar-diquark construction.
Rather than selecting a single microscopic picture, the multimodal setup allows both mechanisms to be treated within the same evolution framework.
A second key ingredient of {\tt PQ5Q1.1} is the systematic treatment of fragmentation uncertainties.
Perturbative fragmentation missing higher-order uncertainties (F-MHOUs) are estimated through correlated scale variations, while fragmentation nonperturbative wave-function uncertainties (F-NPWFs) are probed through controlled deformations of the transverse-momentum structure entering the bound-state input.
We investigate semi-inclusive $\PQc$ plus jet production in the high-energy regime by combining collinear fragmentation with NLL energy resummation matched to NLO hard dynamics.
Predictions are obtained through the \textsc{Jethad} framework and its symbolic interface \textsc{symJethad}~\cite{Celiberto:2020wpk,Celiberto:2022rfj,Celiberto:2023fzz,Celiberto:2024mrq,Celiberto:2024swu,Celiberto:2025csa}.
The resulting setup is particularly relevant for present and future high-energy facilities.
The HL-LHC~\cite{Apollinari:2015wtw} will substantially enlarge the available heavy-flavor data sample, while the 100~TeV FCC program~\cite{FCC:2025lpp,FCC:2025uan,FCC:2025jtd} would extend the accessible kinematic domains even further.

\section{Multimodal fragmentation of pentaquarks and applications}
\label{sec:pheno}
The {\tt PQ5Q1.1} construction is based on two complementary initial-scale fragmentation mechanisms for all-heavy pentaquarks.
In the direct multiquark mode, the constituent heavy quark fragments into a compact color-singlet $S$-wave configuration through a Suzuki-inspired description that retains transverse-momentum effects~\cite{Suzuki:1977km,Farashaeian:2024son}.
A second realization adopts a diquark-quark-diquark picture, in which the pentaquark is organized as $|{\cal D}(QQ)\,\bar Q\,{\cal D}(QQ)\rangle$, with ${\cal D}(QQ)$ denoting a colored, tightly correlated heavy diquark, and the initial fragmentation input is modeled within a scalar-diquark approximation~\cite{Farashaeian:2024cpd}.
These two structurally distinct mechanisms are embedded in a common multimodal framework, allowing their phenomenological impact to be assessed on the same footing.
The scale dependence of the resulting FFs is described within the HF-NRevo scheme.
For {\tt PQ5Q1.1}, only the constituent-heavy-quark channel is modeled at the starting scale, while all remaining partonic components are dynamically generated through DGLAP evolution.
The initial conditions are therefore directly evolved through the numerical all-order stage of HF-NRevo, with the direct and scalar-diquark modes starting from their respective evolution-ready scales.
This setup preserves the mass dependence of the pentaquark input while providing a consistent high-scale description within the collinear fragmentation framework.

To investigate the collider phenomenology of all-heavy pentaquark production, we employ the hybrid high-energy and collinear factorization (HyF) framework~\cite{Celiberto:2020tmb,Bolognino:2021mrc}, which is particularly suited to semi-inclusive processes characterized by large rapidity separations~\cite{Celiberto:2015yba,Celiberto:2016ygs,Celiberto:2018muu,Golec-Biernat:2018kem,Celiberto:2022rfj,Celiberto:2022kxx,Celiberto:2022keu,Celiberto:2024omj,Celiberto:2022gji}.
For simplicity, in the following we focus on the all-charm state $\PQc$, although the same fragmentation and phenomenological formalism has also been developed for the all-bottom sector~\cite{Celiberto:2026_PQQ_HL_LHC}.
In HyF, logarithmically enhanced contributions in the high-energy limit are resummed through BFKL dynamics, while the identified final states are described within standard collinear factorization through PDFs and FFs.
The resulting formulation combines the resummed hard-scattering kernel with impact factors encoding the production of the tagged pentaquark and the recoiling jet.
Our predictions are obtained at $\NLLp$ accuracy, where next-to-leading logarithmic energy resummation is matched to NLO collinear ingredients, and are compared with the corresponding $\LL$ and $\HENLOp$ approximations. 
Here, $\LL$ denotes the leading-logarithmic resummed prediction combined with LO impact factors, while $\HENLOp$ represents its fixed-order high-energy counterpart through NLO$^+$ accuracy, retaining the corresponding energy-enhanced contributions.
This setup provides a natural environment for testing the interplay between high-energy radiation and heavy-hadron fragmentation in pentaquark-plus-jet production.
Missing higher-order effects in the hard subprocess are estimated through standard renormalization- and factorization-scale variations (H-MHOUs).

\begin{figure*}[!t]
\centering

   \includegraphics[scale=0.315,clip]{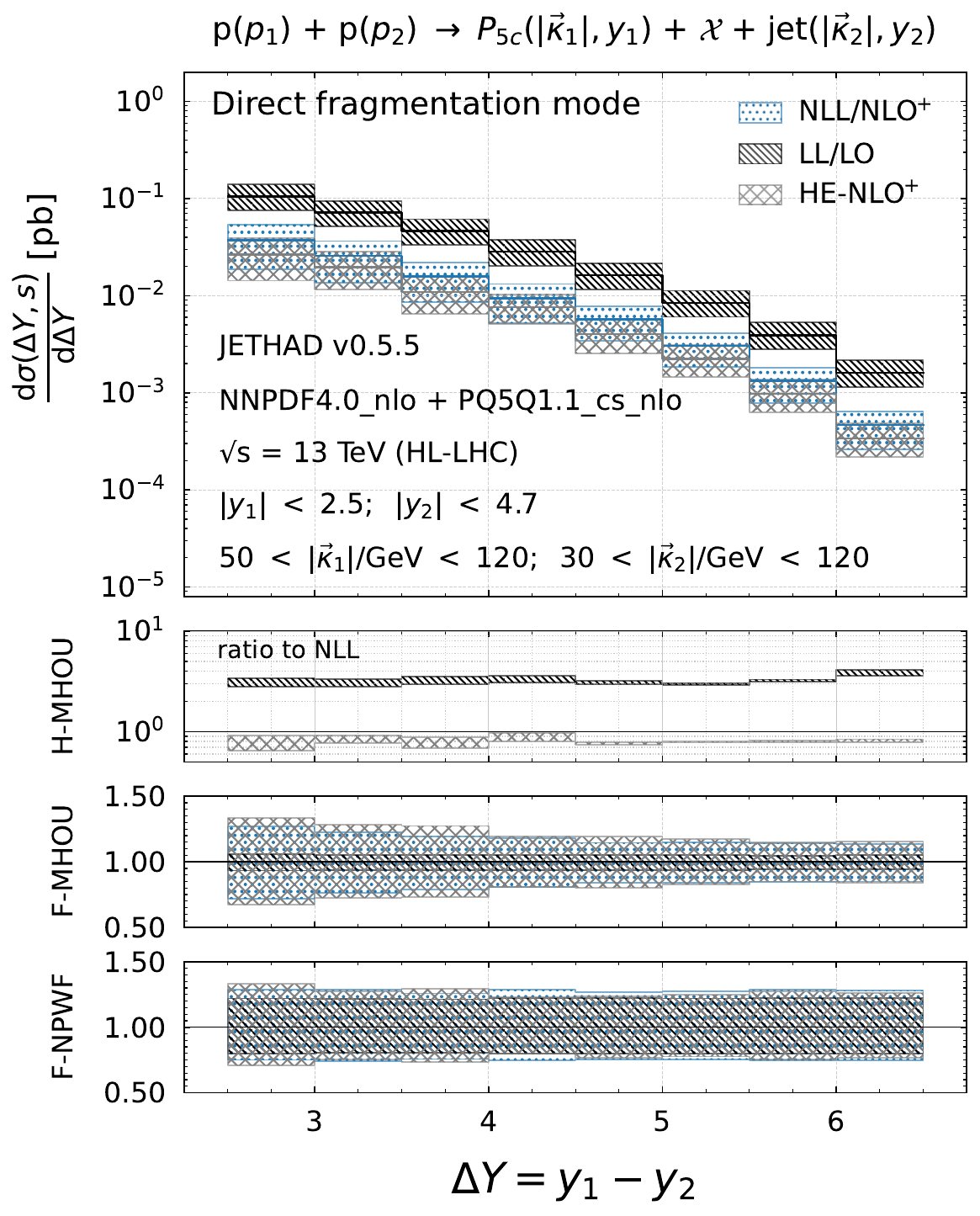}
   \hspace{0.20cm}
   \includegraphics[scale=0.315,clip]{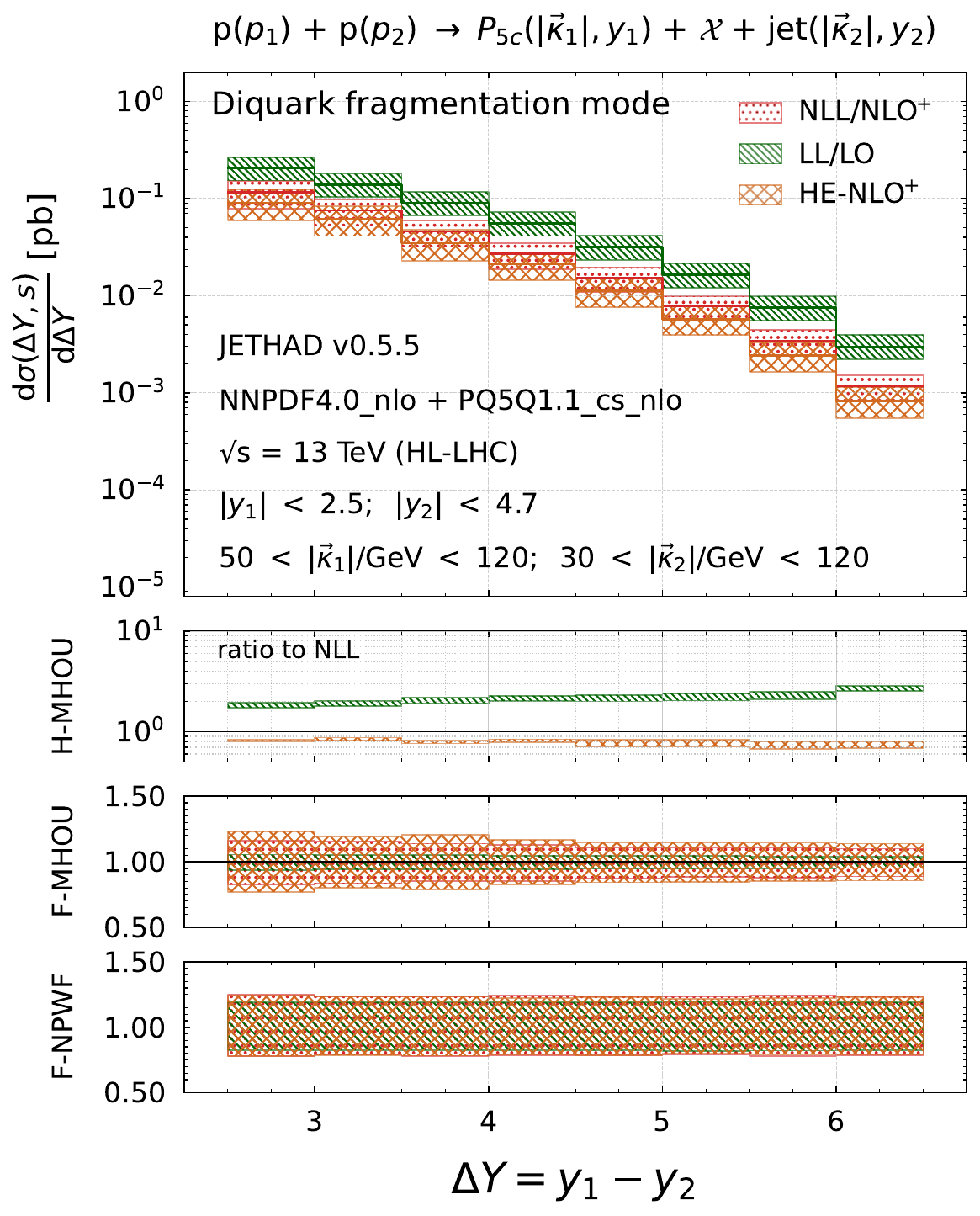}

   \vspace{0.35cm}

   \includegraphics[scale=0.315,clip]{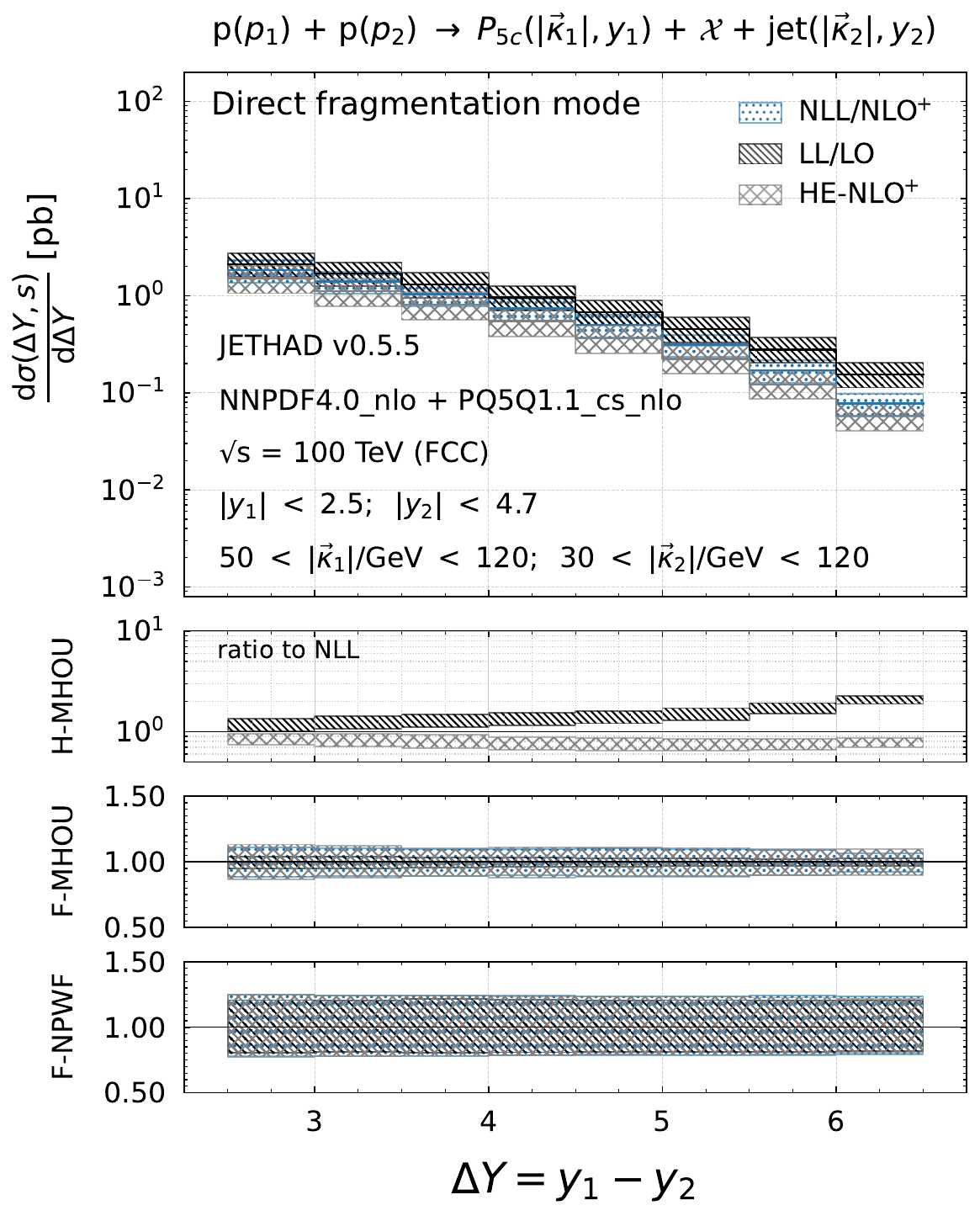}
   \hspace{0.20cm}
   \includegraphics[scale=0.315,clip]{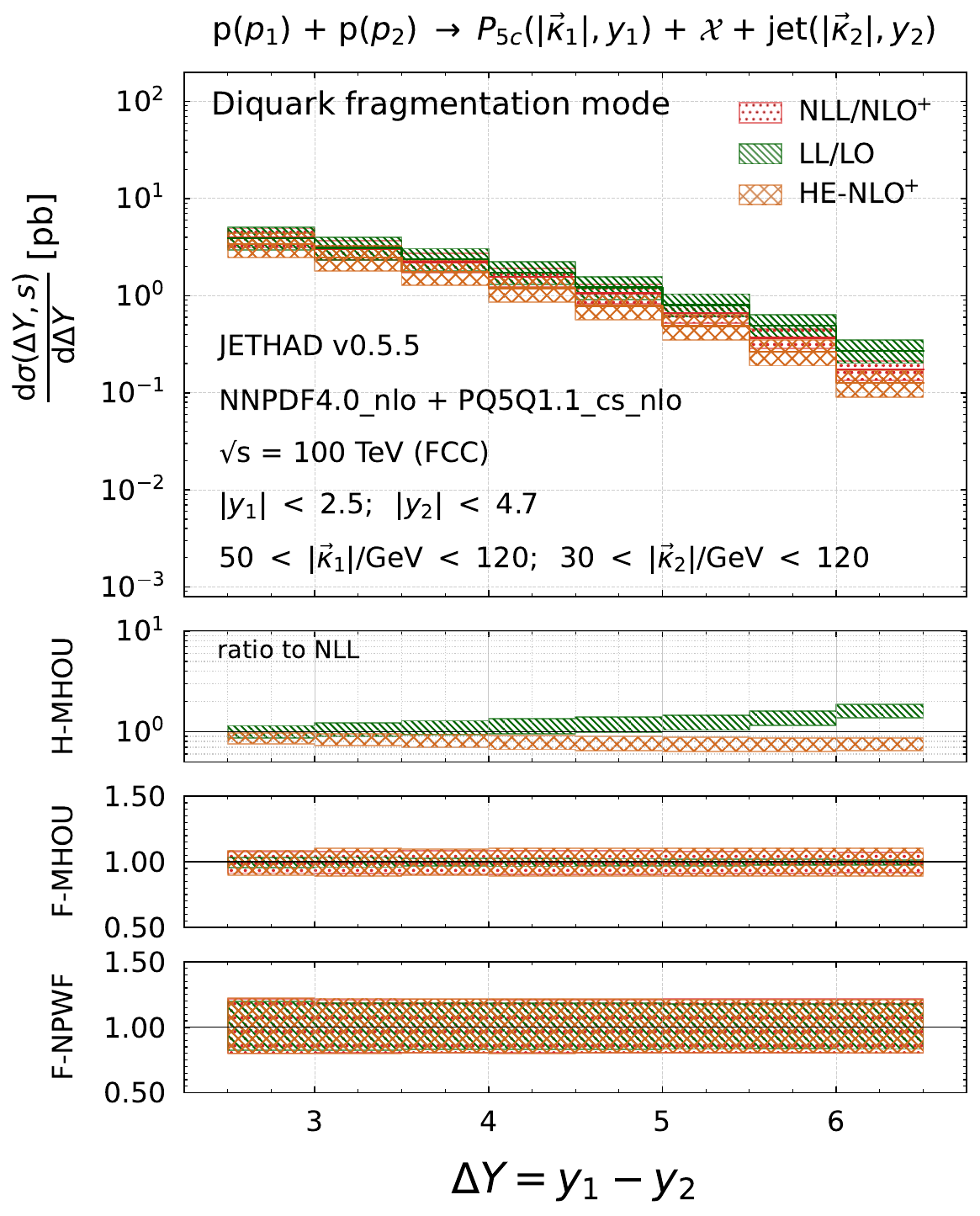}

\caption{$\DY$ rates for semi-inclusive $\PQc$ plus jet production at $\sqrt{s}=13$~TeV (HL-LHC, upper panels) and 100~TeV (FCC, lower panels), for the direct (left) and scalar-diquark (right) fragmentation modes.
The shaded bands in the main panels denote the total uncertainty, obtained by combining H-MHOU, F-MHOU, F-NPWF, and phase-space integration effects.
The ancillary panels show: $(i)$ the ratios of the $\LL$ and $\HENLOp$ predictions to the $\NLLp$ baseline, including H-MHOU variations only; and $(ii)$--$(iii)$ the F-MHOU and F-NPWF uncertainties, normalized to the corresponding central prediction.
\vspace{-0.40cm}
}

\label{fig:pheno}
\end{figure*}

Figure~\ref{fig:pheno} summarizes our predictions~\cite{Celiberto:2026rdk} for semi-inclusive $\PQc$ plus jet production as a function of the rapidity interval $\DY = y_1-y_2$, considering both the direct (left panels) and scalar-diquark (right panels) fragmentation modes at the 13~TeV HL-LHC (upper panels) and at a 100~TeV FCC (lower panels).
The tagged pentaquark and jet are selected with LHC-like transverse-momentum and rapidity cuts, chosen to mimic realistic experimental acceptances and, in particular, to provide a proxy for configurations accessible in CMS-like analyses~\cite{Khachatryan:2016udy}.
The sizable rapidity separation between the two tagged objects enhances sensitivity to the high-energy regime, where multiple hard emissions populate the interval and energy-logarithmic contributions become increasingly relevant.
This is reflected in the visible separation between the $\LL$, $\NLLp$, and $\HENLOp$ predictions, especially at the HL-LHC, while the overall perturbative pattern becomes more regular at FCC energies.
In contrast to light-hadron production, where large NLL corrections and threshold logarithms can strongly affect the perturbative series~\cite{Bolognino:2018oth,Celiberto:2020wpk}, heavy-hadron emissions exhibit the characteristic \emph{natural stability} pattern~\cite{Celiberto:2022grc}, reflecting the stabilizing role of heavy-flavor fragmentation at large transverse momentum.

A comparison between the two fragmentation mechanisms shows that the scalar-diquark mode generally yields larger rates than the direct one, while preserving a very similar $\DY$ dependence.
This indicates that the multimodal structure primarily affects the normalization of the cross section, but remains visible after convolution with the hard-scattering dynamics.
The ancillary panels provide a direct assessment of the theoretical stability of the calculation.
The first ratio panel highlights the impact of high-energy radiative corrections and of hard-scale variations, showing that the $\NLLp$ prediction remains under good control despite sizable departures from the $\LL$ approximation.
The lower panels isolate fragmentation-related uncertainties: F-MHOUs remain generally moderate and relatively flat over the explored $\DY$ range, whereas F-NPWF effects are somewhat broader but mainly act as an overall normalization-like deformation of the spectrum.
Taken together, these results indicate that the resummed series remains stable under both NLL corrections and scale variations, while the multimodal fragmentation dependence survives the convolution with the hard process.
The enhancement of the overall rates at 100~TeV further illustrates how future collider energies can provide a higher-rate and perturbatively more stable environment for testing the production dynamics of all-charm pentaquarks.

\section{Conclusions and Outlook}
\label{sec:conclusions}
We have introduced the {\tt PQ5Q1.1} family of collinear FFs for all-heavy $S$-wave pentaquarks, with phenomenological emphasis on all-charm configurations.
The new determination extends {\tt PQ5Q1.0} by combining compact multiquark and scalar-diquark fragmentation modes with a systematic treatment of perturbative and nonperturbative uncertainties.
F-MHOUs are generated through correlated scale variations, while F-NPWF effects probe the transverse-momentum structure of the bound-state input within a replica-like framework.
Using these FFs, we have studied semi-inclusive pentacharm-plus-jet production at NLL/NLO$^+$ accuracy from the 13~TeV HL-LHC to the 100~TeV FCC.
The two fragmentation modes yield distinct normalizations but similar rapidity dependence, showing that information on the underlying formation mechanism survives the hard-process convolution.
Predictions also exhibit the characteristic natural stability of heavy-flavor observables, together with substantially enhanced rates at FCC energies.
A further perspective concerns sensitivity to intrinsic charm.
Studies of $J/\psi$ plus charmed-jet production at the EIC~\cite{Flore:2020jau,AbdulKhalek:2021gbh,Khalek:2022bzd,Abir:2023fpo} and of axial-vector tetraquarks~\cite{Celiberto:2025vra} suggest that heavy exotic final states can probe intrinsic heavy-quark dynamics~\cite{Brodsky:1980pb,Ball:2022qks,Guzzi:2022rca,NNPDF:2023tyk}.
Extending this connection to pentaquarks could provide a complementary bridge between proton structure and exotic-hadron formation~\cite{Mikhasenko:2012km,Hsiao:2015nna,Vogt:2024fky}.
Overall, {\tt PQ5Q1.1} provides an uncertainty-aware, multimodal framework for leading-power pentaquark fragmentation, linking exotic-hadron structure, heavy-flavor fragmentation, and precision high-energy QCD.

\section*{Acknowledgments}
\label{sec:acknowledgments}

We are supported by the Atracci\'on de Talento Grant n. 2022-T1/TIC-24176 (Madrid, Spain).

\vspace{-0.05cm}
\begingroup
\setstretch{0.6}
\bibliographystyle{bibstyle}
\bibliography{bibliography}
\endgroup

\end{document}